\documentclass[12pt]{article}
\usepackage{graphicx} 
\usepackage{amsmath,amssymb,amsfonts,mathtools}
\usepackage{bm}
\usepackage{makecell}
\usepackage{microtype}
\usepackage{authblk}
\usepackage{cite}
\usepackage{url}

\usepackage[margin=1in]{geometry}

\usepackage{xcolor}

\newcommand{\AIGCmode}{1}
\definecolor{aigc_color}{HTML}{A67C3D}

\newcommand{\AIGC}[1]{%
  \ifcase\AIGCmode
  \or
    #1%
  \or
    {\color{aigc_color}#1}%
  \fi
}

\newcommand{\Notemode}{1}

\definecolor{note_color}{HTML}{37787D}
\newcommand{\Note}[1]{
  \ifcase\Notemode
  \or
    {\color{note_color}Note: #1}%
  \fi
}
\usepackage[hidelinks]{hyperref}

\title{Post-hoc refinement of multi-task jet flavour tagging with auxiliary readouts}

\author[1]{Yuyang Lou\thanks{Email: lou2022@mail.ustc.edu.cn}}
\author[2]{Bingxuan Liu\thanks{Email: liubx28@mail.sysu.edu.cn}}
\author[1]{Hongtao Yang\thanks{Email: hongtaoyang@ustc.edu.cn}}

\affil[1]{University of Science and Technology of China, 96 Jinzhai Road, 230026 Hefei, China}
\affil[2]{Shenzhen Campus of Sun Yat-sen University, 66 Gongchang Road, 518100 Shenzhen, China}
\date{}

\begin{document}

\maketitle

\textbf{Abstract:} Domain knowledge can inform auxiliary tasks that guide representation learning and improve main-task performance. In many multi-task architectures, however, the auxiliary predictions are not directly
used by the main-task classifier. We investigate whether a separately
trained classifier can exploit these predictions to further improve
performance, using jet flavour tagging as a case study. A simplified Transformer inspired by the ATLAS GN2 algorithm is
trained jointly for jet flavour classification, track-origin
classification and pairwise vertex association. Lightweight
downstream classifiers are subsequently trained on combinations
of frozen representations and auxiliary predictions. For a benchmark dataset of 3M jets, allocating 25\% of the training
sample to downstream refinement increases the mean light-jet
rejection at 85\% $b$-tagging efficiency from 55.6 to 60.7,
exceeding the value of 57.1 obtained by training the upstream
model on the full training sample. Refinement can also improve light-jet and $c$-jet rejection
simultaneously at 70\% $b$-tagging efficiency when reusing
upstream training data. Performance gains are observed across
a broad range of auxiliary-loss configurations. With cached upstream features, training this downstream classifier requires only 1.2\% of the full-data Transformer training time. These results demonstrate the practical potential of post-hoc refinement for extracting
additional performance from existing multi-task models. 

\textbf{Keywords:} Multi-task learning, Post-hoc refinement, Jet flavour tagging, Auxiliary-task readout, Transformer
\section{Introduction}
\label{sec:introduction}

Modern machine learning increasingly relies on scaling model
capacity and training-data volume to improve performance~\cite{
bahri2024scaling,hoffmann2022computeoptimal}. Scaling laws have
also been investigated in jet classification, including top
tagging and boosted-jet tagging~\cite{batson2025jetscaling,
vigl2026boostedscaling}. More recent studies have explored
scaling in multi-task heavy-flavour tagging and the relationship
between foundation-model pretraining and downstream tagging
performance~\cite{atlas2026carpedatum,vigl2026hepscaling,
uslu2026predict}.

Such developments place increasing demands on computational
resources. In particle physics, these include both the GPU
resources required for model training and the CPU resources
needed to generate labelled simulated events~\cite{atlas2010simulation}.
This motivates the development of inexpensive methods for
extracting additional performance from already trained models.

Multi-task learning provides a particularly interesting setting
for such investigations. Auxiliary tasks introduce inductive
biases that can improve the performance of the main
task~\cite{caruana1997multitask}. In a typical shared-encoder
architecture, auxiliary objectives influence the learned
representation through a combined training loss, while the
main-task head alone provides the final prediction. When
auxiliary tasks are informed by domain knowledge, their
predictions may expose physically meaningful structures in
the input data. A natural question is whether these predictions
can be exploited further by a separately trained classifier
after joint training is complete.

Previous studies have demonstrated the benefits of exploiting
intermediate task predictions and task-specific features through
learned cross-task interactions, as exemplified by
PAD-Net~\cite{xu2018padnet} and MTI-Net~\cite{vandenhende2020mtinet}.
These developments motivate investigating the utility of
auxiliary predictions in a post-hoc setting, where the upstream
representations and task-specific predictors remain frozen.

In this work, we use jet flavour tagging as a testbed for these comparisons. At the Large Hadron Collider (LHC), high-energy proton--proton collisions produce many particles, and collimated groups of these particles are reconstructed as jets~\cite{evans2008lhc}. Jet flavour tagging aims to identify the flavour of a jet from the properties of its constituents. Identifying heavy-flavour jets is important for many physics analyses, including measurements of Higgs boson properties and searches
for physics beyond the Standard Model~\cite{atlas2026gn2,atlas2023flavourtagging,cms2018heavyflavour,bols2020deepjet,cms2024upart,atlas2025higgs,atlas2025exotics}. 

Heavy-flavour hadrons can travel a measurable distance before decaying, producing charged-particle tracks that originate away from the primary collision point. These displaced decay patterns help identify the jet flavour and motivate auxiliary tasks with a direct physical interpretation~\cite{hflav2023averages,atlas2023flavourtagging}. In the ATLAS experiment at the LHC, the GN2 model represents each jet using a variable-size set of reconstructed tracks and uses a Transformer to predict jet flavour, with auxiliary tasks that classify individual track origins and predict whether pairs of tracks share a common decay vertex~\cite{atlas2026gn2}. This connects a global classification task with local and pairwise auxiliary predictions derived from a shared representation. Recent developments have extended the range of auxiliary
objectives considered in flavour tagging to include $b$-jet
energy regression and heavy-flavour charge
identification~\cite{atlas2026gn3,atlas2026heavyflavourcharge}.

In this work, we investigate post-hoc refinement using a
simplified GN2-inspired Transformer. We train lightweight
downstream classifiers to perform the original jet flavour
classification task using different combinations of the
frozen pooled jet representation, predicted track origins and
pair-derived features. An embedding-only classifier serves
as a reference for assessing the benefits of richer readouts.

We consider two practical scenarios. In the first, a fixed
training sample is divided between upstream and downstream
training. In the second, the downstream classifier reuses
the training data of an existing upstream model. We further
investigate the dependence of refinement gains on auxiliary-loss
weights and compare refinement with increasing upstream model
capacity. These studies aim to establish whether inexpensive
downstream classifiers can improve tagging performance and
provide practical guidance for the development of multi-task
models.  

The remainder of this paper is organised as follows: Section~\ref{sec:method} describes the model and evaluation protocol, Section~\ref{sec:results} presents the results, Section~\ref{sec:discussion} discusses the practical applications and related work, followed by a summary offered in Section~\ref{sec:conclusion}.

\section{Methodology}
\label{sec:method}

\subsection{A simplified model inspired by GN2}
\label{sec:gn2-simple}

We use a simplified GN2-inspired model comprising a shared Transformer encoder and three prediction heads for jet-flavour classification, track-origin prediction, and pairwise common-vertex association. 

Each jet is represented by a variable-size set of reconstructed
tracks, supplemented by the jet kinematic variables. The main
task is to classify each jet as a $b$-jet, a $c$-jet or a
light-flavour jet. The track-origin auxiliary task is a local classification into eight categories provided by truth track labels, including pileup, fake, primary, from $b$, from $b\to c$, from $c$, from $\tau$, and other secondary tracks. Finally, the track-pair auxiliary task predicts whether two tracks originate from the same vertex. For two distinct valid tracks with defined truth-vertex indices, the target is one when the indices agree and zero otherwise. This formulation connects a global prediction with local and pairwise auxiliary supervision, using the physical structure within a jet to guide the learning of a shared representation.

For each track, 19 track features are concatenated with the jet transverse momentum $p_T$ and pseudorapidity $\eta$. For the model configuration described here, the resulting 21-dimensional inputs are processed by a two-layer input embedding network with hidden and output dimensions of 48. A shared Transformer~\cite{vaswani2017attention} then models interactions among tracks through six pre-normalised encoder layers, each with four attention heads, a feed-forward width of 96, and a dropout rate of 0.1. The encoder produces a contextual representation $h_i$ of dimension 48 for each valid track. A shared linear layer assigns a scalar score to each embedding, which is then used to compute the pooled jet representation $g$ through attention pooling over the valid tracks.
Three parallel task heads read out these shared representations, each using one hidden layer of width 16 followed by an output layer. The jet-flavour head receives $g$ and produces three class logits, which are converted to probabilities using softmax. The origin head receives the concatenation of $h_i$ and $g$ and produces eight track-origin logits, which are likewise converted to probabilities using softmax. The pair head receives the two track representations $h_i$ and $h_j$ together with $g$, and produces a scalar logit $z_{ij}$ for each ordered track pair $(i,j)$. For downstream refinement, the logit is converted to a common-vertex probability $P_{ij}=\sigma(z_{ij})$ using the sigmoid function, with scores for padded tracks and self-pairs set to zero.

The simplified model retains the shared-encoder architecture
and multi-task training strategy of GN2, while reducing the
embedding dimension from 256 to 48 and simplifying the
task-specific prediction heads. These modifications reduce
the total number of trainable parameters from approximately
2.3M to 0.12M, making systematic studies of downstream
refinement computationally tractable.

\begin{figure}[htbp]
  \centering
  \includegraphics[width=0.95\textwidth]{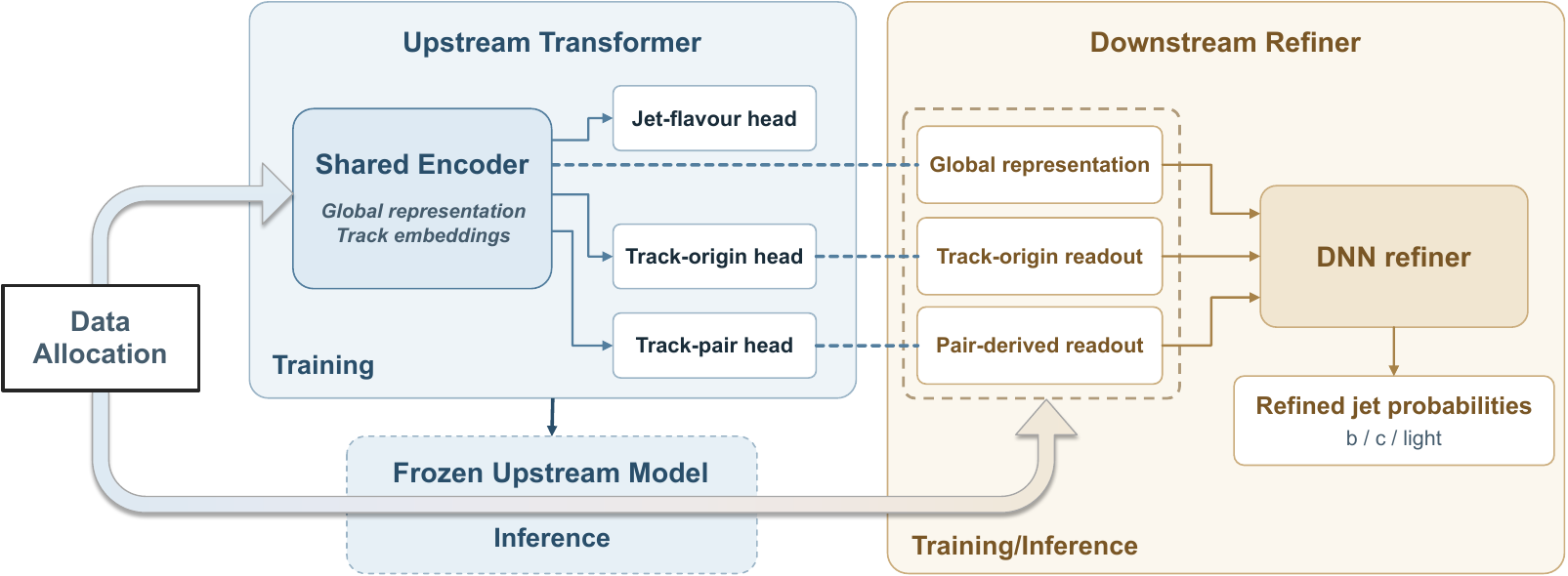}
  \caption{Post-hoc refinement pipeline using a GN2-inspired simplified model. The upstream Transformer is trained with three tasks, and its frozen representations and auxiliary predictions are used as inputs to the downstream refinement classifiers.}
  \label{fig:pipeline}
\end{figure}

This GN2-inspired simplified model serves as the upstream backbone. During upstream training, the three losses jointly update the shared encoder, so that the auxiliary tasks influence the representation used for jet classification.  After training, we freeze the upstream model and retain both its representations and its predicted auxiliary probabilities for the downstream refinement stage. Figure~\ref{fig:pipeline} illustrates the structure of this simplified model and the two-stage training pipeline.  

\subsection{Downstream refinement classifiers}
\label{sec:refinement}

We consider four downstream deep neural networks (DNNs)
that differ in their input features. All four use a fully
connected classifier with three hidden layers of widths
128, 64 and 32, ReLU activations, a dropout rate of 0.1
and a three-class output layer. Track-origin predictions
and pair-derived features are pooled using the frozen
upstream attention weights. Only jet-flavour truth labels
are used for downstream supervision.

\begin{itemize}
    \item DNN-embed: using the frozen pooled jet representation $g$, which provides an embedding-only reference for comparisons with auxiliary-task predictions. This model has 48 inputs and 16,707 trainable parameters.
    \item DNN-origin: concatenating the pooled jet representation with 8 attention-pooled track-origin predictions. This model has 56 inputs and 17,731 trainable parameters.
    \item DNN-pair: concatenating the pooled jet representation with a pair-derived representation from the track-pair head. For each track, a normalised pair-probability-weighted average of other valid track embeddings is formed. The mean, maximum, and sum of neighbour probabilities are appended, excluding padded tracks and self-pairs, to obtain the pair-derived representation after attention pooling. This model has 99 inputs and 23,235 trainable parameters.
    \item DNN-ori-pair: concatenating the pooled jet representation with both the 8 attention-pooled track-origin predictions and the pair-derived representation from the track-pair head. This model has 107 inputs and 24,259 trainable parameters.
\end{itemize}

\subsection{Training and evaluation protocol}
\label{sec:protocol}

We use the JetSet dataset from the CERN Open Data
Portal~\cite{atlas2025jetset}, containing jets from simulated
$t\overline{t}$ events. Up to 40 selected tracks are retained
per jet, ordered by the absolute value of the lifetime-signed
transverse impact-parameter significance. Padded entries
are masked, and input features are normalised using statistics
from the corresponding training partition.

Datasets containing 1M, 3M and 5M jets are considered.
Each dataset is divided into training (70\%), validation
(10\%) and test (20\%) samples using a fixed random seed
of 42. The upstream and downstream models share the same
validation and test samples.

For disjoint training, the training sample is further
partitioned at the event level between the upstream and
downstream stages. We scan allocations from 100/0 to 5/95
in steps of five percentage points, where 100/0 denotes
upstream training on the full training sample. For data
reuse, the upstream model is trained on the full training
sample, and the downstream classifier is trained on a
subset of that same sample. Unless otherwise stated, the
benchmark configuration uses 3M total jets and a 75/25
training-data allocation.

The selected jet flavour composition is $b:c:\mathrm{light}=1:1:2$, and a kinematic resampling of the training partitions is employed using the $c$-jet $p_T$ and $\eta$ distributions as a reference. This kinematic resampling is not applied to the validation or test set. The upstream Transformer model is trained with the default loss defined in Equation~\eqref{eq:training_loss}, where $L_{\rm jet}$ is the three-class weighted cross-entropy with class weights $(2,2,1)$ for $(b,c,\mathrm{light})$, $L_{\rm origin}$ is the eight-class weighted cross-entropy over the truth labels of track origin, and $L_{\rm pair}$ is the binary cross-entropy with logits for the pairwise vertex association task. The training uses AdamW~\cite{loshchilov2019adamw} with an initial learning rate of $10^{-3}$, weight decay of $10^{-4}$, and a batch size of 512 jets for up to 100 epochs. The learning rate is reduced when the validation jet loss plateaus. The checkpoint with the lowest validation $L_{\rm jet}$ is selected for downstream frozen feature generation and final evaluation.

\begin{equation}
L = L_{\rm jet} + 0.5 L_{\rm origin} + 1.5 L_{\rm pair}
\label{eq:training_loss}
\end{equation}

The downstream DNN is trained on frozen upstream features using AdamW~\cite{loshchilov2019adamw} with an initial learning rate of $10^{-3}$, weight decay of $10^{-4}$, and a batch size of 1024 jets for up to 50 epochs. The learning rate is also reduced, and early stopping is applied. The checkpoint with the lowest validation class-weighted cross-entropy loss is selected for final evaluation. Each upstream configuration is trained with five independent
random seeds. For each resulting upstream model, downstream
training is repeated with five additional seeds. Rejection
is averaged over the five downstream runs associated with
each upstream model, and the reported mean and standard
deviation are calculated across the five upstream models.

Evaluated on the test set, each model yields jet flavour probabilities $(p_b,p_c,p_{\rm light})$. We define the $b$- and $c$-jet discriminant functions in Equation~\eqref{eq:discriminant}, which are used to establish the performance evaluation metric. The coefficients follow the same convention as the ATLAS GN2 study~\cite{atlas2026gn2} without $\tau$-jet probability, balancing the rejection of different flavour classes. A working point is defined by setting a threshold on $D_b$ ($D_c$) to achieve a fixed selection efficiency for signal jets. The background rejection is defined as the inverse of the efficiency of jets with other flavours. We compare the light-jet and $c$-jet rejection at 70\% and 85\% $b$-tagging efficiency, and light-jet and $b$-jet rejection at 30\% $c$-tagging efficiency. The upstream Transformer and downstream refiners were trained in PyTorch on NVIDIA A10 GPUs with 24~GB memory.

\begin{equation}
D_b = \log\frac{p_b}{0.2p_c+0.8p_{\rm light}}, 
\qquad
D_c = \log\frac{p_c}{0.3p_b+0.7p_{\rm light}}
\label{eq:discriminant}
\end{equation}

\section{Results}
\label{sec:results}

We investigate the potential of post-hoc refinement under different
training conditions. A central question is whether, given a fixed
training-data budget, reserving a fraction of the data for downstream
refinement can be more effective than using the entire sample for
upstream training. From a practical perspective, we also explore
whether an existing model can benefit from refinement by reusing
its training data. In addition, we investigate whether the refinement gains persist across
different auxiliary-loss configurations and compare refinement
with the more conventional strategy of increasing upstream
model capacity.

\subsection{Dependence on training-data allocation}
\label{sec:data-alloc}

\begin{figure}[htbp]
  \centering
  \includegraphics[width=0.95\linewidth]{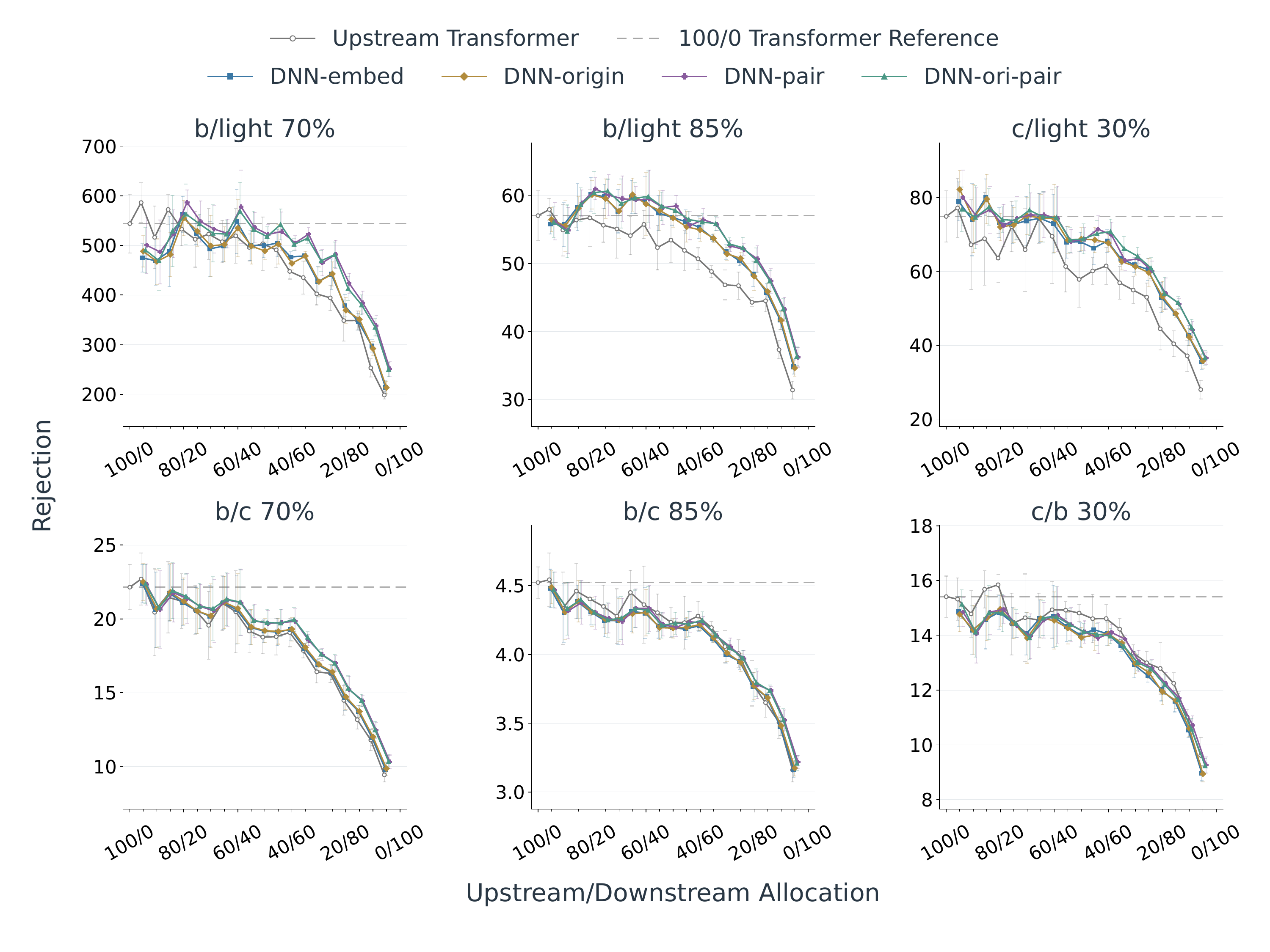}
  \caption{Training-data allocation scan for 3M total jets. The panels show rejection at 70\% and 85\% $b$-tagging efficiency and 30\% $c$-tagging efficiency. Black curves are quadratic fits to the upstream performance.}
  \label{fig:data_allocation}
\end{figure}

Figure~\ref{fig:data_allocation} shows the dependence of tagging
performance on the allocation of a fixed training-data budget.
At selected allocations with 15--50\% of the training data
reserved for downstream training, refinement yields higher
mean light-jet rejection than the full-data Transformer.
The improvement is most pronounced at 85\% $b$-tagging
efficiency. DNN-pair and DNN-ori-pair generally outperform
DNN-embed and DNN-origin in light-jet rejection at both
$b$-tagging working points. Improvements in the separation
of $b$- and $c$-jets are less consistent.

\begin{figure}[htbp]
\centering
\includegraphics[width=0.95\linewidth]{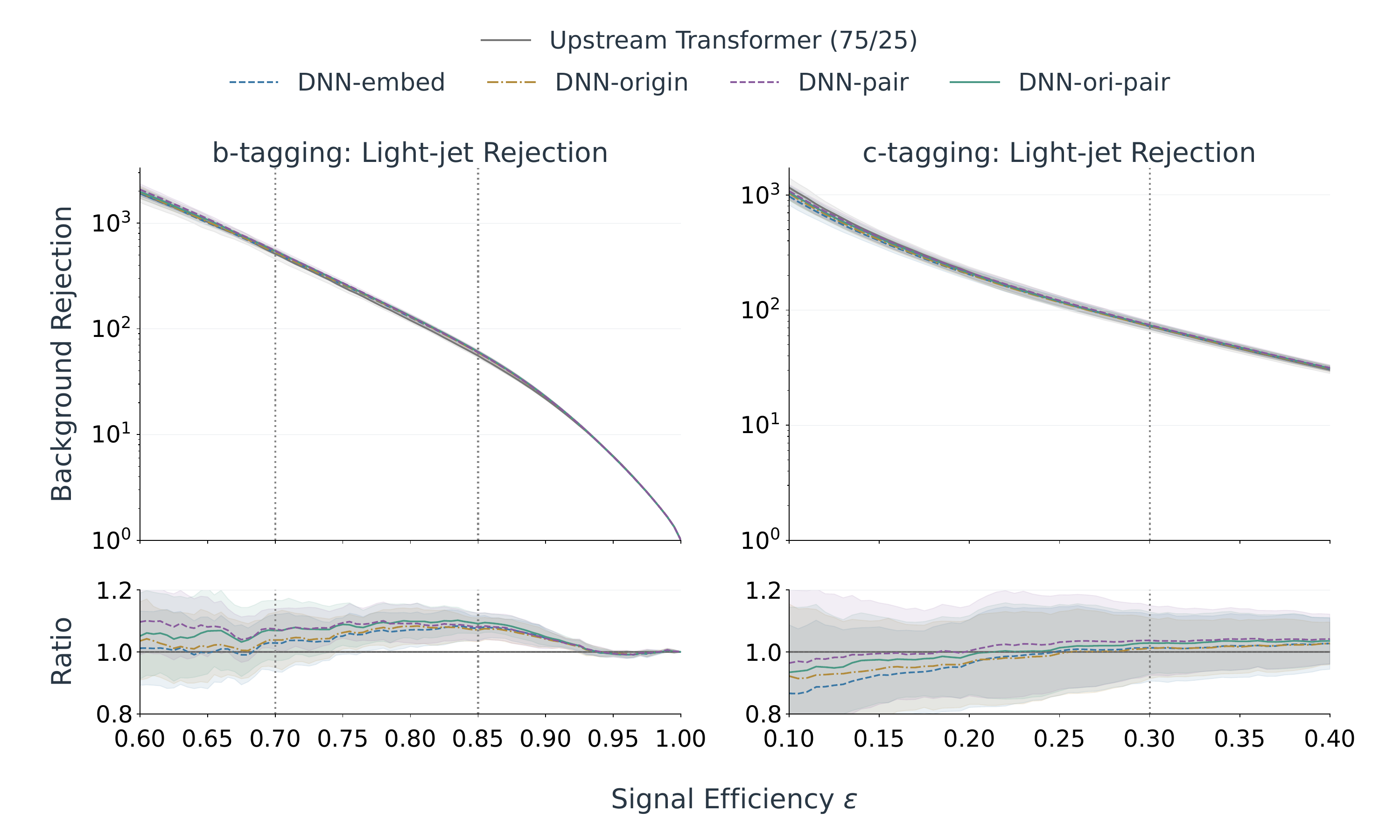}
\caption{Light-jet rejection curves that compare four basic refiners with the corresponding upstream baseline under the 75/25 data allocation, with shaded bands indicating standard deviations.}
\label{fig:rejection_improvement}
\end{figure}

For the benchmark 75/25 allocation, Figure~\ref{fig:rejection_improvement} shows improvements in
light-jet rejection over a broad range of $b$-tagging
efficiencies and more modest gains at $c$-tagging efficiencies
above 25\%. As shown in Table~\ref{tab:model_size_rejection},
all four refiners improve upon their upstream Transformer at
both $b$-tagging working points. At 85\% $b$-tagging efficiency,
DNN-ori-pair increases the mean light-jet rejection from
55.6 to 60.7, exceeding the full-data Transformer value of 57.1.
Additional allocation studies using 1M and 5M jets are
presented in Appendix~\ref{sec:1m_5m_allocation}.

\begin{table}[htbp]
  \centering
  \caption{Light-jet rejection obtained using 3M total jets. Transformer rows specify the upstream data allocation, and all refiners use a 75/25 allocation.}
  \label{tab:model_size_rejection}
  \vspace{0.5em}

  \begin{tabular}{@{}lccc@{}}
    \hline
    Model and Allocation & \makecell{$b$/light\\$\epsilon_b=70\%$} & \makecell{$b$/light\\$\epsilon_b=85\%$} & \makecell{$c$/light\\$\epsilon_c=30\%$} \\
    \hline
    \makebox[6em][l]{Transformer} (75/25) & \(512.3 \pm 56.2\) & \(55.6 \pm 2.5\) & \(72.2 \pm 6.8\) \\
    \makebox[6em][l]{Transformer} (100/0) & \(543.9 \pm 59.2\) & \(57.1 \pm 3.7\) & \(74.9 \pm 6.9\) \\
    \hline
    \makebox[6em][l]{DNN-embed} (75/25) & \(523.2 \pm 21.3\) & \(59.9 \pm 1.8\) & \(72.7 \pm 5.1\) \\
    \makebox[6em][l]{DNN-origin} (75/25) & \(528.7 \pm 30.7\) & \(59.6 \pm 2.9\) & \(72.6 \pm 4.8\) \\
    \makebox[6em][l]{DNN-pair} (75/25) & \(548.2 \pm 41.1\) & \(60.1 \pm 3.0\) & \(74.4 \pm 5.9\) \\
    \makebox[6em][l]{DNN-ori-pair} (75/25) & \(543.5 \pm 18.5\) & \(60.7 \pm 1.8\) & \(73.9 \pm 5.3\) \\
    \hline
  \end{tabular}
\end{table}

\subsection{Reusing the upstream training data}
\label{sec:data-reuse}

\begin{figure}[htbp]
  \centering
  \includegraphics[width=0.95\linewidth]{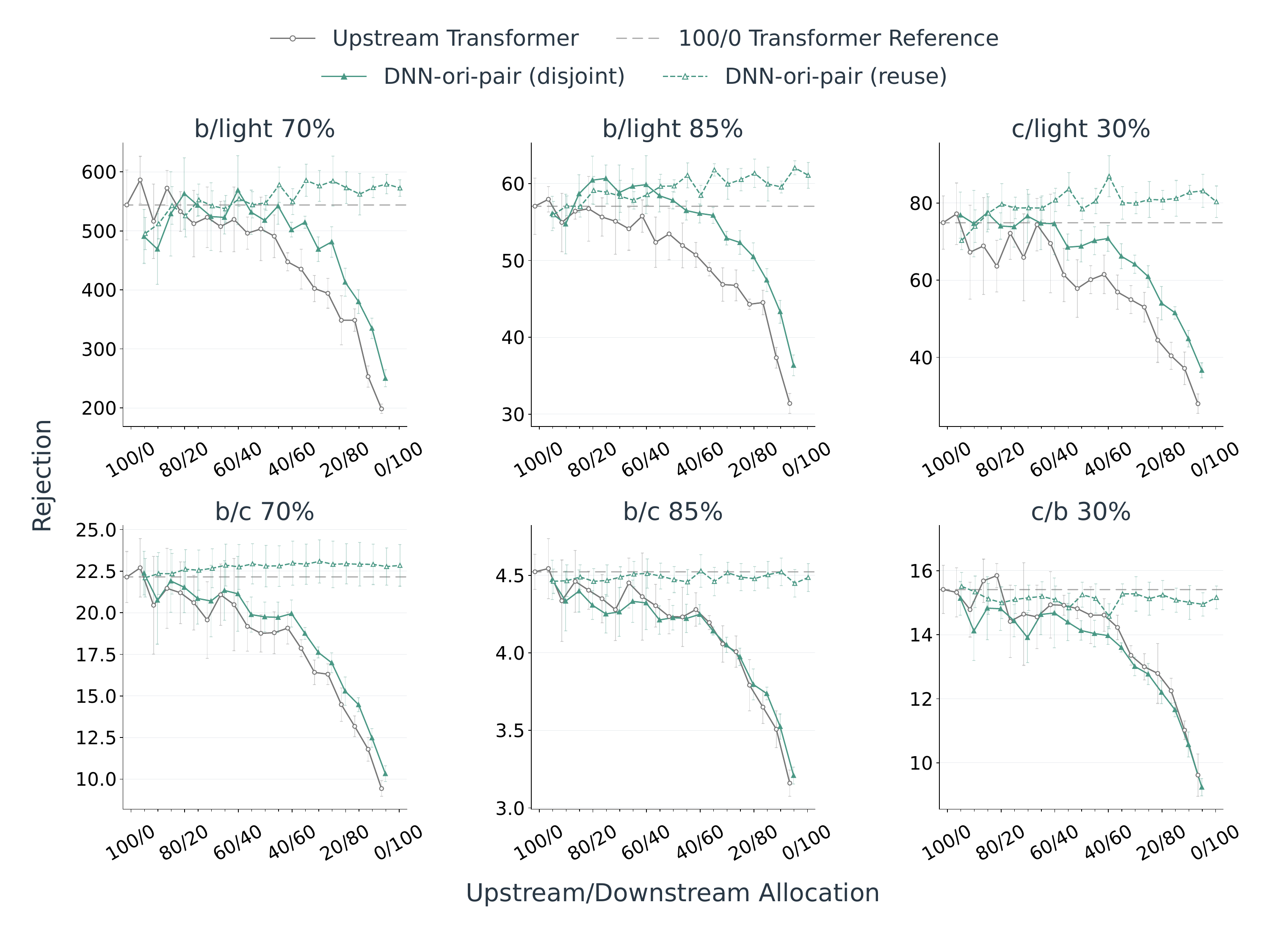}
  \caption{Background rejection of DNN-ori-pair as a function
of the downstream training fraction for disjoint and reused
training data. The upstream Transformer is trained on the
full training sample in the reuse scenario.}
  \label{fig:training_reuse}
\end{figure}

We next consider a practical scenario in which an upstream
Transformer has already been trained on all available training
data. Figure~\ref{fig:training_reuse} compares the performance
of DNN-ori-pair trained on subsets of these data with that
obtained using disjoint training partitions at the same
downstream training fraction.

At 70\% $b$-tagging efficiency, refinement with reused data
improves mean $c$-jet rejection relative to the full-data
Transformer and, for sufficiently large downstream training
fractions, also improves mean light-jet rejection.
At 85\% $b$-tagging efficiency, $c$-jet rejection remains
close to the full-data baseline. At 30\% $c$-tagging
efficiency, $b$-jet rejection is generally higher than
that from disjoint refinement but remains below the full-data
baseline results.  


\subsection{Dependence on auxiliary-loss weights}
\label{sec:loss_grid_scan}

\begin{figure}[htbp]
  \centering
  \includegraphics[width=0.95\linewidth]{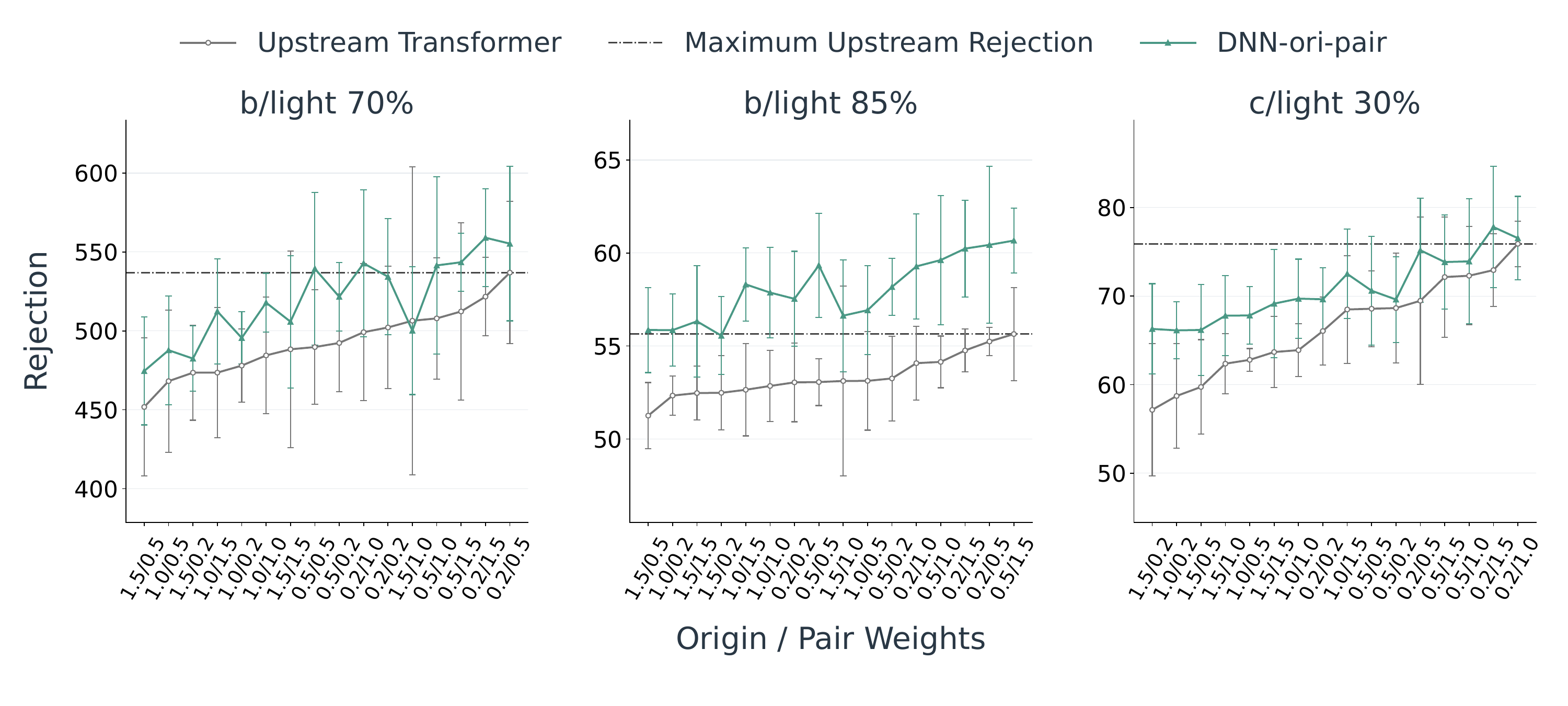}
  \caption{Performance across the 16 auxiliary-loss configurations with 3M total jets and a 75/25 allocation, comparing the upstream Transformer and downstream DNN-ori-pair refiner.}
  \label{fig:loss_grid_scan}
\end{figure}

We next examine whether post-hoc refinement gains persist across auxiliary-loss configurations, including settings with lower upstream rejection within the scanned grid. In this experiment, we use 3M jets in total with a 75/25 allocation, and vary the weights of the auxiliary losses in Equation~\eqref{eq:loss_grid}. Each of $\alpha$ and $\beta$ takes a value in $\{0.2,0.5,1.0,1.5\}$, yielding 16 configurations. Figure~\ref{fig:loss_grid_scan} compares the light-jet rejection performance of the upstream Transformer and the downstream DNN-ori-pair refiner, with configurations sorted by upstream performance.

\begin{equation}
  L = L_{\rm jet} + \alpha L_{\rm origin} + \beta L_{\rm pair}
  \label{eq:loss_grid}
\end{equation}

DNN-ori-pair achieves higher mean light-jet rejection than
its corresponding upstream model in 15 of the 16 configurations
at 70\% $b$-tagging efficiency and in all 16 configurations
at both 85\% $b$-tagging and 30\% $c$-tagging efficiency.
Among configurations with upstream mean rejection below the
maximum for each working point, refinement exceeds that maximum
in 5, 14 and 1 configurations, respectively.
These results suggest that post-hoc refinement can recover
performance lost through suboptimal choices of auxiliary-loss
weights.

\subsection{Comparison with increased upstream model complexity}
\label{sec:enhanced_task_head}

Since downstream refinement introduces additional trainable
parameters, we investigate whether comparable gains can be
obtained by increasing the capacity of the upstream Transformer.
We increase the embedding dimension from 48 to 52, 56 and 60,
with the feed-forward dimension set to $2d_{\mathrm{model}}$
and all other hyperparameters unchanged. The resulting models
contain approximately 142k, 164k and 188k trainable parameters,
respectively, compared with 122k for the benchmark Transformer.
Table~\ref{tab:enhanced_task_head} compares the wider
Transformers trained on the full training sample with the
refiners using the benchmark 75/25 allocation.


\begin{table}[htbp]
  \centering
  \caption{Light-jet rejection for wider upstream Transformers and downstream refiners using 3M total jets. Training allocations are specified by row. Parameter counts include both stages where applicable, and 48D denotes the default embedding dimension.}
  \label{tab:enhanced_task_head}
  \vspace{0.5em}

  \begin{tabular}{@{}lcccc@{}}
    \hline
    Model and Allocation & \makecell{Parameters\\(in total)} & \makecell{$b$/light\\$\epsilon_b=70\%$} & \makecell{$b$/light\\$\epsilon_b=85\%$} & \makecell{$c$/light\\$\epsilon_c=30\%$} \\
    \hline
    \makebox[8em][l]{Transformer 48D} (75/25) & 122,077 & \(512.3 \pm 56.2\) & \(55.6 \pm 2.5\) & \(72.2 \pm 6.8\) \\
    \makebox[8em][l]{Transformer 48D} (100/0) & 122,077 & \(543.9 \pm 59.2\) & \(57.1 \pm 3.7\) & \(74.9 \pm 6.9\) \\
    \makebox[8em][l]{Transformer 52D} (100/0) & 142,421 & \(577.5 \pm 75.3\) & \(57.7 \pm 4.4\) & \(75.0 \pm 12.3\) \\
    \makebox[8em][l]{Transformer 56D} (100/0) & 164,333 & \(556.1 \pm 58.3\) & \(58.0 \pm 3.1\) & \(72.9 \pm 12.1\) \\
    \makebox[8em][l]{Transformer 60D} (100/0) & 187,813 & \(594.1 \pm 68.1\) & \(59.0 \pm 4.6\) & \(77.1 \pm 4.9\) \\
    \hline
    \makebox[8em][l]{DNN-embed 17k} (75/25) & 138,784 & \(523.2 \pm 21.3\) & \(59.9 \pm 1.8\) & \(72.7 \pm 5.1\) \\
    \makebox[8em][l]{DNN-ori-pair 24k} (75/25) & 146,336 & \(543.5 \pm 18.5\) & \(60.7 \pm 1.8\) & \(73.9 \pm 5.3\) \\
    \hline
  \end{tabular}%
\end{table}

At comparable parameter counts, the 52-dimensional Transformer
achieves higher mean light-jet rejection than DNN-ori-pair
at 70\% $b$-tagging efficiency (577.5 versus 543.5),
while DNN-ori-pair performs better at 85\% (60.7 versus 57.7).

\section{Discussion}
\label{sec:discussion}

The performance gains observed with DNN-embed indicate that the pooled jet representation contains useful information
that is not fully exploited by the original jet-classification head. Further improvements obtained with pair-based refiners suggest that a richer readout of the upstream model can be beneficial. Since these refiners also access individual track embeddings, the respective contributions of track-level representations and auxiliary predictions remain an
interesting question for further investigation.

\subsection{Exploring more expressive downstream architectures}
\label{sec:downstream_complexity}


The basic refiners summarise track-pair predictions through a set of pooled features. A more expressive alternative is to exploit the graph structure naturally associated with
these predictions. We therefore introduce DNN-graph, which treats tracks as nodes and their predicted pair probabilities as directed edge weights. A message-passing layer updates the frozen track embeddings, followed by mean and maximum pooling to construct a graph representation. This representation is combined with the pooled jet representation, pooled origin predictions and attention-pooled pair scores before classification. DNN-graph uses the same fully connected classifier architecture as the basic refiners and contains 40,867 trainable parameters.

We also investigate whether similar improvements can be
achieved by enlarging the upstream jet-classification head
while retaining
the standard encoder and auxiliary heads. We denote these models by
Transformer Eh. The jet-head widths are chosen to give total parameter
counts similar to those of the corresponding refinement pipelines.
Transformer Eh models are trained jointly on the full training pool
(100/0), whereas the refiners use a 75/25 allocation.

\begin{figure}[htbp]
  \centering
  \includegraphics[width=0.95\linewidth]{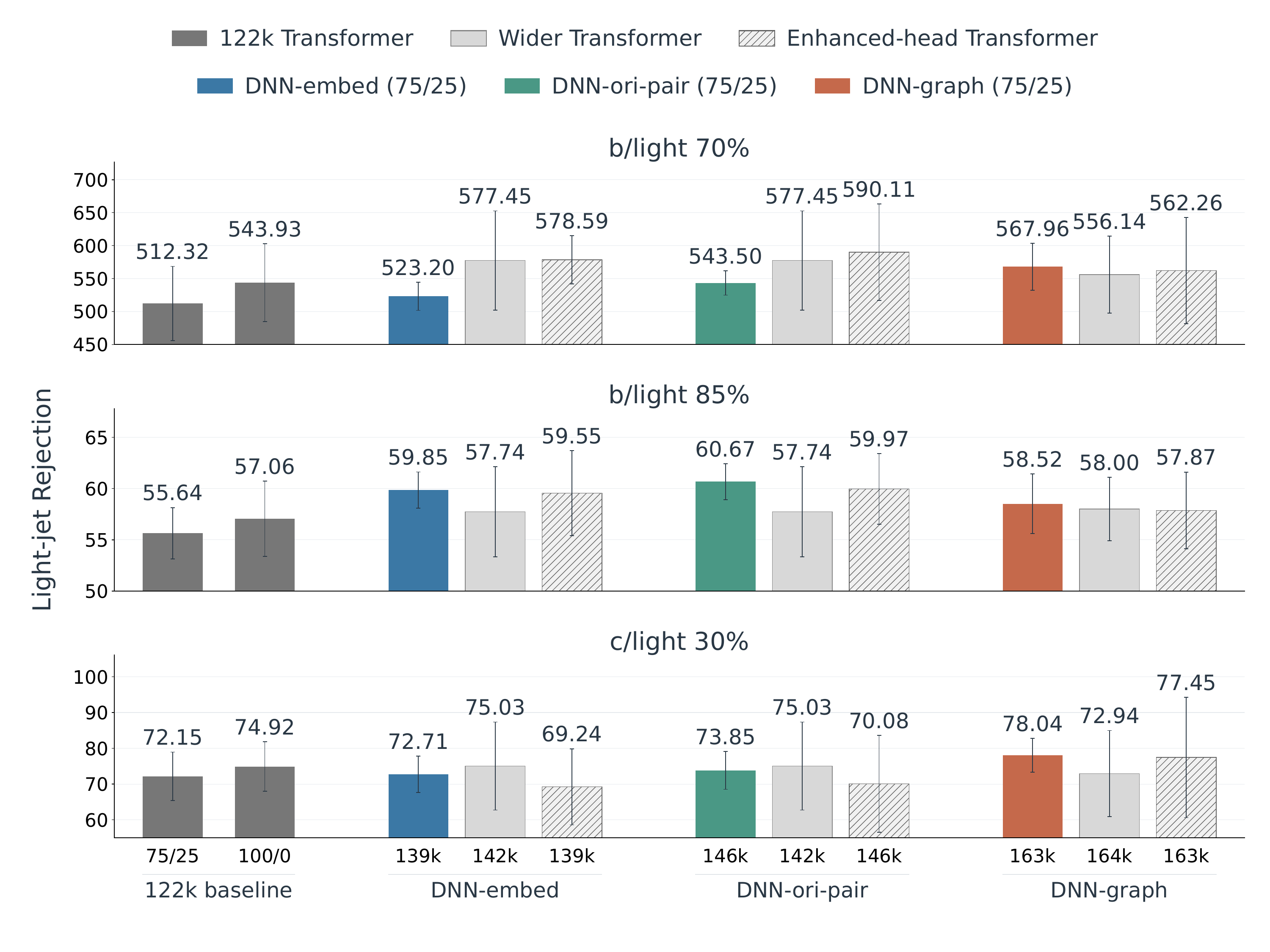}
  \caption{
    Light-jet rejection at 70\% and 85\% $b$-tagging efficiency and
    30\% $c$-tagging efficiency using 3M total jets.
    Refinement pipelines use the standard 122k-parameter upstream
    Transformer with a 75/25 training-data allocation. Wider Transformers
    and Transformer Eh are trained on the
    full training pool, with approximately matched total parameter
    counts. The standard Transformer is shown at both allocations.
    Parameter counts include both stages for refinement pipelines.
    }
  \label{fig:capacity_comparison}
\end{figure}

Figure~\ref{fig:capacity_comparison} compares these approaches
using 3M jets. Relative to DNN-ori-pair, DNN-graph increases
the mean light-jet rejection from 543.5 to 568.0 at 70\%
$b$-tagging efficiency and from 73.9 to 78.0 at 30\%
$c$-tagging efficiency, while DNN-ori-pair retains higher
rejection at 85\% $b$-tagging efficiency. At similar total
parameter counts, DNN-graph achieves mean rejection comparable
to or higher than that of both the wider Transformer and
the Transformer Eh at all three working points.

\subsection{Practical implications}
\label{sec:practical_guide}

A practical advantage of post-hoc refinement is its low
training cost once the upstream representations and predictions
have been cached. For the 3M-jet benchmark, the upstream
Transformer required an average of 234.2 and 176.4 minutes
for 100 epochs at the 100/0 and 75/25 allocations, respectively.
Using cached features from the 75/25 Transformer,
DNN-ori-pair and DNN-graph required an average of 2.8 and
9.0 minutes, respectively, over 17 epochs. These correspond
to 1.2\% and 3.8\% of the full-data Transformer training time.
The downstream timings exclude feature extraction and cache
generation.

This relatively low cost makes refinement particularly
attractive when a trained model is already available.
By reusing the original training data, alternative readouts
can be explored without generating additional labelled
samples or repeating upstream training. When developing
a model from scratch, reserving part of the training data
for downstream refinement provides another way to exploit
a limited training sample.

Post-hoc refinement may also assist the development of
multi-task architectures. As the number of auxiliary tasks
increases, optimising their relative loss weights becomes
increasingly expensive. The performance recovery observed
across the loss-weight scan suggests that inexpensive
downstream classifiers can be used to assess the potential
for further improvements before committing resources to
additional upstream optimisation.



\subsection{Connections with previous work}
\label{sec:connection}

The reuse of intermediate predictions has a substantial history in
jet flavour tagging. In the ATLAS DL1 family, outputs from specialised
track-based and vertex-based algorithms are combined by a high-level
neural network~\cite{atlas2023flavourtagging}. DL1r incorporates outputs from a recurrent neural network, while
DL1d uses the Deep Sets-based DIPS algorithm together with other
low-level tagging information~\cite{atlas2026gn2}. These approaches establish the value
of combining complementary descriptions of tracks and displaced
decay structure. GN2 subsequently adopts a shared Transformer that
processes track information directly and is trained jointly for
jet flavour classification, track-origin classification, and
pairwise vertex association. Its auxiliary objectives guide
the shared representation through physically motivated supervision~\cite{atlas2026gn2}.
A related approach, differentiable vertex fitting with NDIVE,
integrates learned track weighting and a vertex-fitting algorithm
into an end-to-end trainable network, making reconstructed
vertex geometry available to subsequent prediction~\cite{smith2023ndive}.
Our approach combines elements of these developments by
using a separately trained classifier to exploit both the
representations and auxiliary predictions of a frozen
multi-task tagger.

Jet foundation-model studies provide a further connection to the
reuse of learned representations. Masked particle modelling~\cite{golling2024mpm} and
the OmniLearn~\cite{mikuni2025omnilearn} and OmniLearned~\cite{bhimji2026omnilearned} frameworks investigate representations
that can support multiple downstream applications, reducing the
need to learn each task independently from scratch. Our study examines the complementary question of whether auxiliary predictions provide additional value as inputs
to a separately trained readout of a frozen model. Our results motivate extending this idea to the reuse of auxiliary predictions whenever suitable task-specific outputs are available.

This study also connects to methods that separate representation
learning from prediction. Classifier retraining for long-tailed
recognition~\cite{kang2020decoupling} and deep feature reweighting~\cite{kirichenko2023dfr} demonstrate that a new
classifier can improve performance on the original task while the
feature extractor remains fixed.
In multi-task learning,
PAD-Net~\cite{xu2018padnet} and MTI-Net~\cite{vandenhende2020mtinet} use intermediate task predictions or task-specific
features to improve subsequent predictions through learned cross-task
interactions.
Hybrid post-hoc concept bottleneck models provide a related precedent, where they combine a concept-based predictor with a residual classifier operating on frozen embeddings~\cite{yuksekgonul2023pcbm}. Their concept projections are constructed post hoc, whereas our readouts reuse auxiliary predictors learned jointly with the upstream tagger.

\section{Conclusion}
\label{sec:conclusion}

We have investigated post-hoc refinement of a GN2-inspired
multi-task jet flavour tagger by training lightweight downstream
classifiers on frozen pooled jet representations and auxiliary-task
readouts. Under a fixed training-data budget, allocating part
of the available sample to downstream refinement can yield
better tagging performance than training the upstream model
on the entire sample. For the 3M-jet benchmark with a 75/25 allocation,
DNN-ori-pair increases the mean light-jet rejection at 85\%
$b$-tagging efficiency from 55.6 to 60.7, compared with 57.1
for the full-data Transformer. Refinement can also improve
both light-jet and $c$-jet rejection simultaneously at 70\%
$b$-tagging efficiency when reusing the upstream training
data. Furthermore, improvements in light-jet rejection are
observed across a broad range of auxiliary-loss configurations.

The practical appeal of post-hoc refinement lies in its
low computational cost and compatibility with existing
trained models. With cached upstream features, training
DNN-ori-pair requires only 1.2\% of the full-data Transformer
training time in the benchmark study. This makes refinement
an inexpensive way to explore further performance gains
before generating additional labelled samples, undertaking
extensive hyperparameter optimisation, or increasing
upstream model capacity.

The improvements obtained with relatively simple downstream
classifiers highlight the underexplored potential of
auxiliary-task readouts in multi-task jet tagging. As jet
taggers and jet foundation models continue to grow in size
and complexity, understanding how effectively their learned
representations and auxiliary predictions are exploited
becomes increasingly important. A particularly interesting question is whether increasingly expressive multi-task models eventually exhaust the information available through their auxiliary-task readouts, or whether
such readouts continue to offer complementary predictive
power as model capacity and training-data volume increase.

\section*{Code and Data Availability}

The training and evaluation code are available in the PosthocRefinementCodeRepo repository at \url{https://github.com/VMoonLightV/PosthocRefinementCodeRepo}. 
The simulated $t\bar{t}$ events used in this study are drawn from the ATLAS JetSet dataset publicly available through the CERN Open Data Portal~\cite{atlas2025jetset}.

\section*{Acknowledgements}

We thank Huilin Qu and Dan Guest for their useful suggestions. This work benefits from the clear public documentations on GN2 prepared by the ATLAS collaboration, and the Open Data release from CERN. Yuyang Lou and Hongtao Yang are supported by General Program of National Natural Science Foundation of China (Grant No. 12475102). B.X. Liu is supported by the Shenzhen Campus of Sun Yat-sen University under project 74140-12266027, by the Young Scientists Fund (C Class) of the National Natural Science Foundation of China (Grant No. 12405122), and by the Natural Science Foundation of Guangdong Province (Grant No. 2026A1515012178). During the preparation of this work, the authors used OpenAI Codex and DeepSeek to assist with software development, code review, manuscript revision and language polishing. The authors reviewed and verified the resulting code and text and take full responsibility for the content of this publication.

\section{Appendix}

\subsection{Effect of auxiliary supervision on upstream training}

We assess the contribution of auxiliary supervision by training
the upstream Transformer with different combinations of the
track-origin and track-pair losses. Including both auxiliary
losses improves mean rejection at all six working points
relative to jet-only training. Interestingly, the track-pair
loss alone yields the highest mean rejection at four of the
six working points, while the benefits of track-origin
supervision are less consistent. A similar pattern is observed
in the downstream refinement studies, where pair-derived
features generally provide larger gains than track-origin
predictions alone.

\begin{table}[htbp]
  \centering
  \caption{Background rejection for different auxiliary-loss configurations with 3M total jets and a 100/0 data allocation. The best performance is highlighted in bold.}
  \label{tab:multitask_validation}
\begin{tabular}{@{}lcccc@{}}
    \hline
    Working Point & jet\_only & jet\_origin & jet\_vertex & jet\_origin\_vertex \\
    \hline
    $b$/light 70\% & $537.7 \pm 40.8$ & $504.8 \pm 78.1$ & $\mathbf{583.7 \pm 66.7}$ & $543.9 \pm 59.2$ \\
    $b$/light 85\%  & $53.9 \pm 1.9$ & $54.4 \pm 4.8$ & $\mathbf{57.6 \pm 3.3}$ & $57.1 \pm 3.7$ \\
    $c$/light 30\% & $66.5 \pm 4.9$ & $64.2 \pm 12.0$ & $70.0 \pm 16.8$ & $\mathbf{74.9 \pm 6.9}$ \\
    $b$/$c$ 70\% & $20.2 \pm 1.5$ & $19.7 \pm 2.7$ & $\mathbf{22.8 \pm 3.5}$ & $22.1 \pm 1.5$ \\
    $b$/$c$ 85\% & $4.3 \pm 0.1$ & $4.3 \pm 0.3$ & $4.5 \pm 0.3$ & $\mathbf{4.5 \pm 0.1}$ \\
    $c$/$b$ 30\% & $14.5 \pm 0.8$ & $14.7 \pm 0.6$ & $\mathbf{16.2 \pm 0.6}$ & $15.4 \pm 0.8$ \\
    \hline
\end{tabular}
\end{table}

\subsection{Dependence on dataset size}
\label{sec:1m_5m_allocation}

\begin{figure}[htbp]
  \centering
  \includegraphics[width=0.95\textwidth]{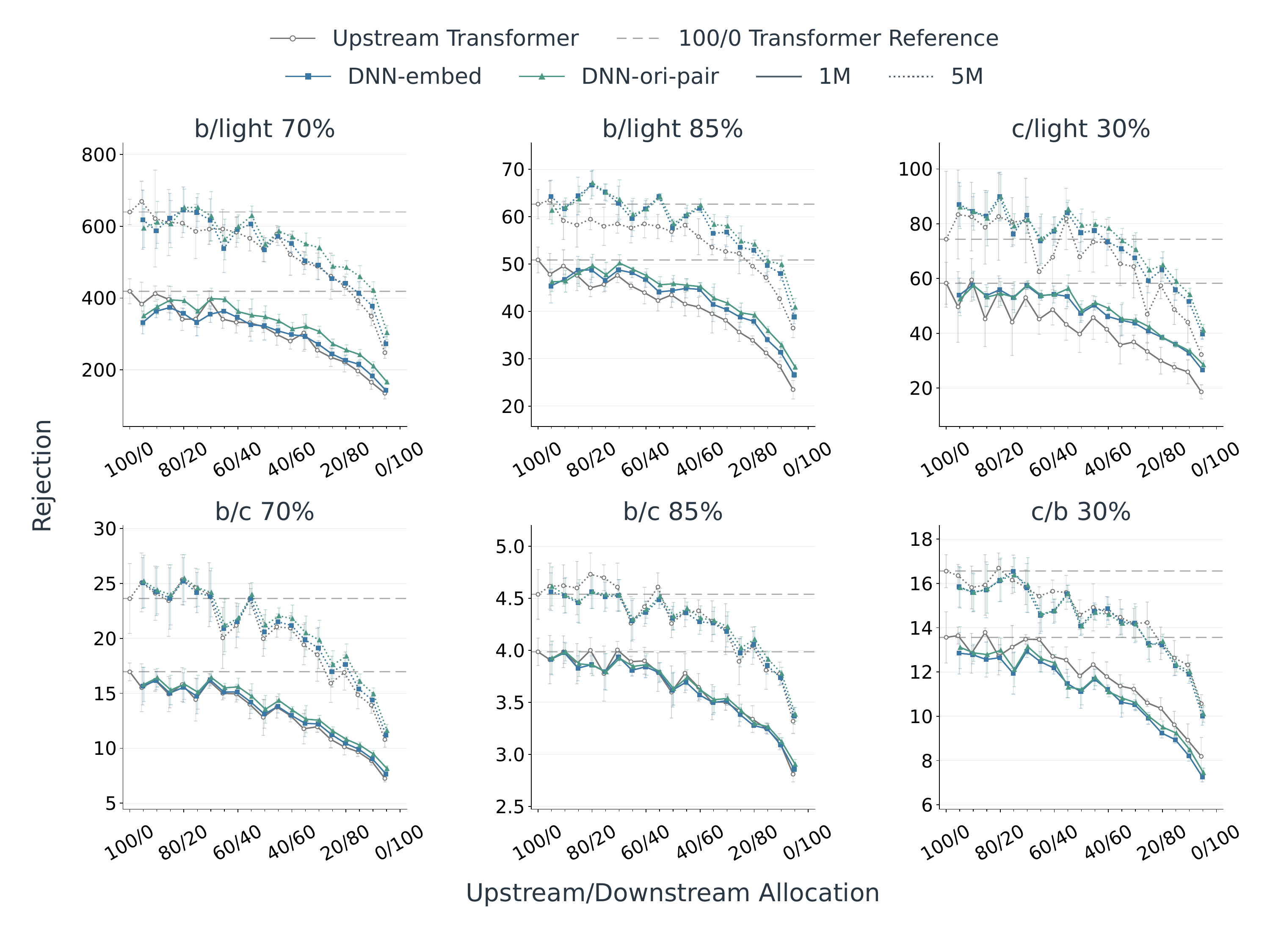}
  \caption{Background rejection for datasets of 1M and 5M jets across disjoint training-data allocations.}
  \label{fig:data_size_scaling}
\end{figure}

We also evaluate post-hoc refinement on datasets of 1M and 5M jets. The results are shown in Figure~\ref{fig:data_size_scaling}. Post-hoc refinement improves rejection at selected working points and allocations across the dataset sizes studied.
The DNN-ori-pair refiner generally achieves higher light-jet rejection than the DNN-embed refiner for both datasets at $b$-tagging efficiencies of 70\% and 85\%, and at a $c$-tagging efficiency of 30\%, achieving the best rejection performance at different data allocations.

\begin{figure}[htbp]
  \centering
  \includegraphics[width=0.95\textwidth]{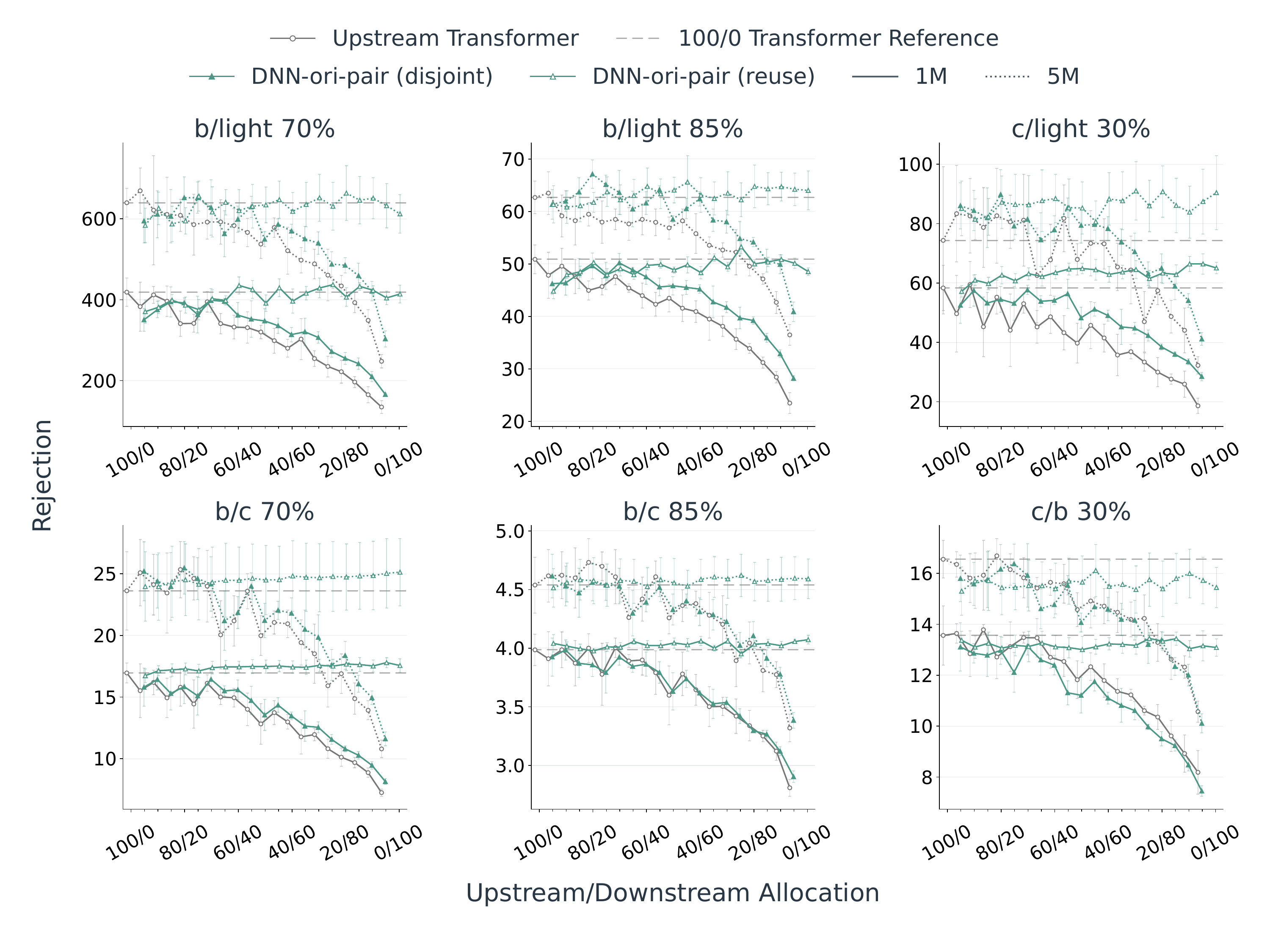}
  \caption{Background rejection for datasets of 1M and 5M jets with disjoint and reused training data at different downstream training fractions.}
  \label{fig:reused_scaling}
\end{figure}

We also evaluate training-data reuse on datasets of 1M and 5M jets, with the results shown in Figure~\ref{fig:reused_scaling}. The improvements in rejection performance remain dependent on the working points and allocations. At 70\% $b$-tagging efficiency, refinement with reused data gives higher mean $c$-jet rejection for both datasets than the full-data upstream baseline across most allocations, while gains in light-jet rejection are less effective. At 85\% $b$-tagging efficiency, refinement with reused data gives higher $c$-jet rejection for both datasets, but improvements in light-jet rejection are only observed for 5M total jets. At 30\% $c$-tagging efficiency, refinement with reused data improves only the light-jet rejection for both datasets.
This indicates that training-data reuse can recover additional background rejection even for larger datasets, without increasing the number of unique labelled training examples.

\clearpage

\bibliographystyle{unsrt_links}
\bibliography{ref}

\end{document}